**RESEARCH**

# BTFA: Behavioral Two Factor Authentication For IAM Systems

**Ahmed Mahfouz[1,2] · Kamal ALMouh[3] · Khouloud Samrouth[3,4] · Nader Bakir[5] · Gerard Chalhoub[6]**

**Abstract**

Traditional user authentication methods, based solely on passwords, are increasingly vulnerable to credential theft, creating a critical need for user-friendly and secure alternatives in Identity and Access Management (IAM) systems. In this paper, we propose Behavioral Two-Factor Authentication (BTFA), a novel user authentication model that enhances the traditional login process by integrating behavioral biometrics as a second layer of verification. By analyzing unique user-interaction patterns such as touch gestures, BTFA authenticates users without imposing any additional burdens. We utilize a Long Short-Term Memory (LSTM) network to analyze touch gestures and sensor data, serving as a dynamic second layer for user authentication during login. A field study was conducted using a custom-developed mobile app with registration and login interfaces, collecting 38542 behavioral samples for model training and validation. The model performance trained using sensor data achieved 97.28% AUC (EER = 6.84%), outperforming touch gestures 78.67% AUC (EER=28.48%) mainly due to stable motion patterns. BTFA sensor-driven approach offers a phishing-resistant, user-friendly two-factor authentication layer, reducing user dependency on the MFA solution during login, particularly in IAM applications where critical and confidential information is accessed and shared, ensuring security and user convenience.

✉ Khouloud Samrouth
k.elsamrout@ul.edu.lb

Ahmed Mahfouz
ahmed.m@aou.edu.om

Kamal ALMouh
kalmouh@gmail.com

Nader Bakir
n.bakir@bau.edu.lb

Gerard Chalhoub
gerard.chalhoub@uca.fr

[1] Faculty of Computer Studies, Arab Open University, Muscat, Oman

[2] Computer Science Department, Faculty of Science, Minia University, Minia, Egypt

[3] Cybersecurity and Forensics Department, Arab Open University, Beirut, Lebanon

[4] Computer Engineering Department, Lebanese University, Beirut, Lebanon

[5] Faculty of Science, Beirut Arab University, Beirut, Lebanon

[6] LIMOS Lab, Université Clermont Auvergne, Clermont-Ferrand, France

## 1 Introduction

Identity and Access Management (IAM) systems require strong authentication to safeguard sensitive data and digital identities. Multi-factor authentication (MFA) combines independent factors to raise the cost of compromise and is now widely deployed [2]. However, common MFA variants (e.g., passwords, one-time codes, push approvals, and tokens) remain vulnerable to diverse attacks and usability frictions [3]. Behavioral biometrics—such as touch gestures and keystroke dynamics—offer a complementary “something you do” signal that is difficult to share or steal and can be captured seamlessly on smartphones [4].

Figure 1 summarizes a generic biometric pipeline covering data acquisition, feature extraction, enrollment, and verification [1]. In this work, we instantiate this pipeline for smartphone-based behavioral signals and study its viability as a second factor within IAM login flows.

In this paper, we investigate whether a behavioral factor computed from short smartphone interactions at login can serve as an effective and usable second factor for IAM. Our objective is to achieve low false-accept and false-reject rates at practical latency and minimal enrollment burden, under the constraint that raw interaction data are collected on-device and learning/thresholding are performed offline.

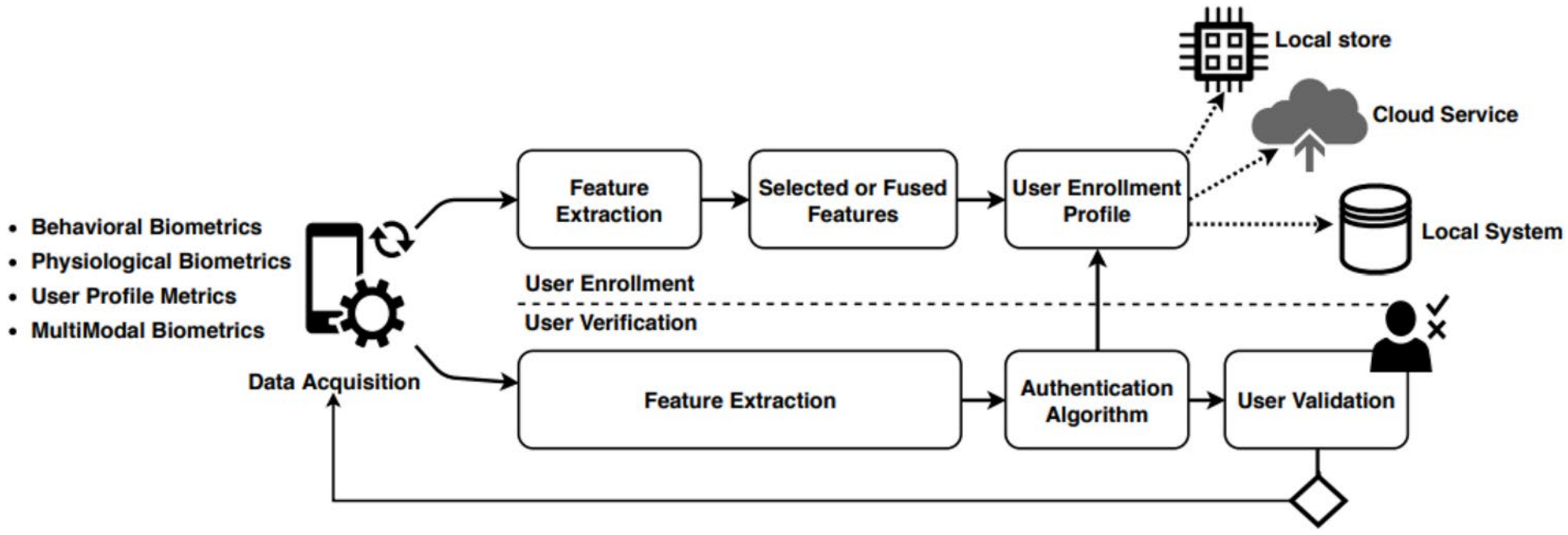

**Fig. 1** User enrollment and verification [1]

In this study, we aim to address the following research questions:

**RQ1** Can behavioral signals serve as an implicit second factor for IAM logins?

**RQ2** How does sensor-only (accelerometer/gyroscope) performance compare to touch-only?

**RQ3** How consistent are authentication results across users?

To answer these questions, we propose *BTFA*—a Behavioral Two-Factor Authentication framework tailored to IAM login. We develop an Android application to collect on-device interaction data during registration and login, and we analyze touch coordinates, velocity/pressure traces, and inertial sensor streams (accelerometer, gyroscope) using a Long Short-Term Memory (LSTM) architecture. A pilot study with 12 participants provides initial evidence of feasibility, with results reported using EER, ROC-AUC, and FAR/FRR at fixed operating points. Our specific contributions are as follows:

- We introduce *BTFA*, a Behavioral two-factor authentication framework for IAM.
- We formalize the evaluation protocol for behavioral MFA in IAM, reporting EER, ROC-AUC, and FAR/FRR at operational targets.
- We implement a data-collection mobile app and curate a pilot dataset of touch and IMU interactions during enrollment and verification.
- We provide an empirical study comparing modality-specific models with an LSTM backbone, and we report practical insights for IAM deployment.

## 2 Background

In this section, we will give a quick background on IAM and behavioral biometrics, highlighting their importance in IT security.

### 2.1 Identity and Access Management (IAM)

IAM revolves around providing authorized users with the appropriate access to necessary resources for legitimate purposes while monitoring the access granted. It focuses on uniquely identifying objects and authentication to confirm a two-party identity relationship [5]. This ensures that users are given the appropriate permissions and access control to resources.

IT professionals prioritize security by protecting systems and networks. Identity and Access Management (IAM) software is advantageous for improving organizational security, reducing non-compliance incidents, and enhancing IT operations effectiveness. The IAM system is a crucial process that links rules and technology, enabling control over user information and access to online services. It involves three core actions: authentication, authorization, and auditing, ensuring the privacy and security of user information [6]. It is considered the best method for measuring the security of the remote access management platform [7]. It integrates policies, technologies, and methods used to control access to digital resources based on identities and to determine the identity of the permission level for these resources [8]. Also, it monitors the authentication, authorization, and access control of regular users and administrators, including privileged access [9].

### 2.2 Behavioral biometrics

Behavioral biometric technology introduces a new paradigm in user authentication. It has the ability to provide information about physical and behavioral traits of a person for the purpose of personal identification in IAM systems [4]. Physiological biometrics use specific sensors like fingerprint scanners, facial features, vocal patterns, and pulse-response signals, but can increase device costs and be deceived by photographs [1]. Behavioral biometrics monitor user behaviors, such as actions and application usage, typing dynamics, and hand movements, in order to identify unattributed habits or actions [10]. It relies on specific biometric traits such as touch gesture, keystroke dynamics, and behavioral sensor profiling [11]. With a large number of data collection and optimization, model training processes, and exploration of advanced deep learning architectures, have enhanced the accuracy and robustness of behavioral authentication models [12]. Physical biometrics are widely used, but newer security systems of behavioral ones like voice recognition, gait recognition, signature recognition, and keystroke dynamics are rapidly growing due to their low deployment costs [13].

## 3 Related work

In this section, we will present a overview of existing work on touch-based biometric authentication, MFA, and the use of AI and ML in IAM.

### 3.1 Touch biometrics-based authentication

The demand for robust user authentication mechanisms has grown as sensitive information is increasingly stored on smartphones [14]. Traditional systems such as PIN codes, fingerprints, and face recognition have shortcomings [15], leading to growing interest in behavioral biometrics for continuous user authentication [16]. Behavioral biometrics, such as keystroke dynamics, touch gesture behaviors, and sensor profiling, have been explored to enhance security without destroying the usability [17]. Touch gesture highlights the potential of touch-based biometrics in improving the user experience and device security [12] and the introduction of the multi-user authentication system for smartphones using touch gesture behaviors [18].

Different touch biometrics have been proposed for continuous user authentication according to touch operations, including keystroke, slide, pinch, and handwriting. Analyzing the touchscreen gestures became one of the most interesting areas to validate and distinguish among users [19]. The swipe is the most used gesture on a mobile device touchscreen [20], in vertical (up, down) and horizontal (left, right) directions. Each touch gesture has features such as length, absolute length, starting and ending coordinates (X and Y), pressure, area, and direction, which vary among users. This will conclude that even if they succeed in stealing private data, behavioral data is generally needed at the same time, which renders the device useless.

Several research studies on behavior-based authentication using biometric traits and different AI models have been explored [21, 22]. Most of these studies were conducted in a controlled environment using custom-built applications [12]. For instance, Abuhamad et al. [1] conducted a comprehensive examination of the most advanced methods for ongoing user authentication that utilize behavioral biometrics obtained from the embedded sensors of cellphones. Although the survey looked at continuous authentication in Internet of Things applications, it focused on key behavioral indicators and gave a short summary of existing solutions from the point of view of artificial intelligence (AI).

### 3.2 Multi-Factor Authentication (MFA)

Multi-Factor Authentication (MFA) has incorporated hardware-based encryption, biological and behavioral features, and the future of two-step verification will require additional behavioral biometric properties [23]. MFA is based on three key principles: knowledge, possession, and inherence. A comprehensive approach should combine these principles based on the security level of the resource [24], which offers a secure alternative to traditional single-factor authentication systems, reducing security risks for both online and offline authentication. Biometric-based authentication is often combined with existing multi-factor authentication (MFA) mechanisms, such as using a fingerprint with one-time passwords (OTPs) sent either via mobile application or via SMS, to enhance user security. Some solutions go further by incorporating a behavioral analytics component that utilizes keystroke dynamics. This allows the system to grant or deny access based on their unique keystroke patterns. Interestingly, the study by Eyono et al. [25] found that despite the use of valid credentials, unauthorized users were consistently denied access. Additionally, behavior-based authentication (BAuth) employs different behavioral traits to detect and alert users against threats [26]. By monitoring user usage patterns and assigning a confidence score to activities, BAuth ensures device ownership. If the confidence score does not match the expected pattern, the user is promptly alerted.

### 3.3 AI and ML transforming IAM systems

Recently, machine learning (ML) has been widely employed in cybersecurity, for example, intrusion and malware detection [27], and biometric-based user authentication [22]. On the other hand, IAM systems are crucial for effectively managing complex IT environments. However, their maintenance often involves the use of multiple passwords and IT personnel, which can lead to a decrease in productivity and the potential misuse of sensitive data [28]. To address these challenges, integrating artificial intelligence (AI) into IAM systems presents a smart and comprehensive solution. Many companies are now adopting AI technology to improve access security and user identity management [29]. By leveraging AI technologies, IAM systems can significantly improve security, efficiency, and user experience, particularly in the context of remote operations and the growing need for digital identities and access control [30], as well as to overcome the limits of traditional algorithms and offer more efficient and scalable approaches to problem solving [31]. Using a behavior-based authentication algorithm generated by the AI model with biometric authentication can be used to unlock an application, that is, one-time authentication acting as two-factor authentication to log in and for continuous authentication after unlocking it [32].

## 4 Proposed BTFA framework

### 4.1 Framework overview

We proposed a behavior-based two-factor authentication (BTFA) framework to enhance the traditional login process by integrating behavioral biometrics as a second layer of verification. We use a Long Short-Term Memory (LSTM) that allows the system to analyze touch gestures and sensor data to authenticate users during login as a dynamic second layer. Our proposed framework comprises several phases that facilitate the collection, processing, and analysis of user data, ensuring a robust authentication mechanism. Figure 2 summarizes BTFA’s two-phase workflow. During *enrollment*, the mobile front end captures brief interaction and motion streams, which are resampled and normalized before segmenting into fixed windows. An LSTM learns temporal representations and produces user-specific decision thresholds chosen on validation to target a desired performance. During *verification* at login, the most recent window is scored; the IAM policy then accepts, or triggers a step-up challenge when the score falls below the threshold. Conceptually, this provides an implicit, on-device second factor that is resistant to credential phishing and reuse because it is derived from behavior rather than a user-entered secret. In our evaluation, the app was used only for data collection; training, threshold selection, and scoring were performed offline to ensure reproducibility and avoid device-specific confounds.

### 4.2 Problem formulation

Let $X^{\text{touch}}$ denote the touch-event sequence and $X^{\text{imu}}$ the synchronous IMU (accelerometer/gyroscope) windows captured during registration. For user $u$, we learn a scorer $f_\theta : \mathcal{S} \rightarrow [0, 1]$ that outputs $s = f_\theta(S)$, the likelihood the actor is the enrolled user. The decision is $\hat{y} = \mathbb{1}[s \geq \tau]$ at operating threshold $\tau$; we target on-device, real-time use as a second factor or for post-login re-authentication.

We assume (i) short interactions ($\leq$ a few seconds) at registration, (ii) on-device capture of raw signals, and (iii) no transmission of raw behavioral data. In this study, the Android app is used *only for data collection*; model training, threshold selection, and evaluation are conducted offline. This formulation directly addresses our research questions posed in the Introduction by quantifying effectiveness, modality contribution, robustness, and operational usability under IAM constraints.

### 4.3 Data acquisition and preprocessing

We instrumented a mobile IAM client to capture behavioral signals during both *registration* and *login*. For each interaction we record: (i) *touch events* with OS timestamps (action

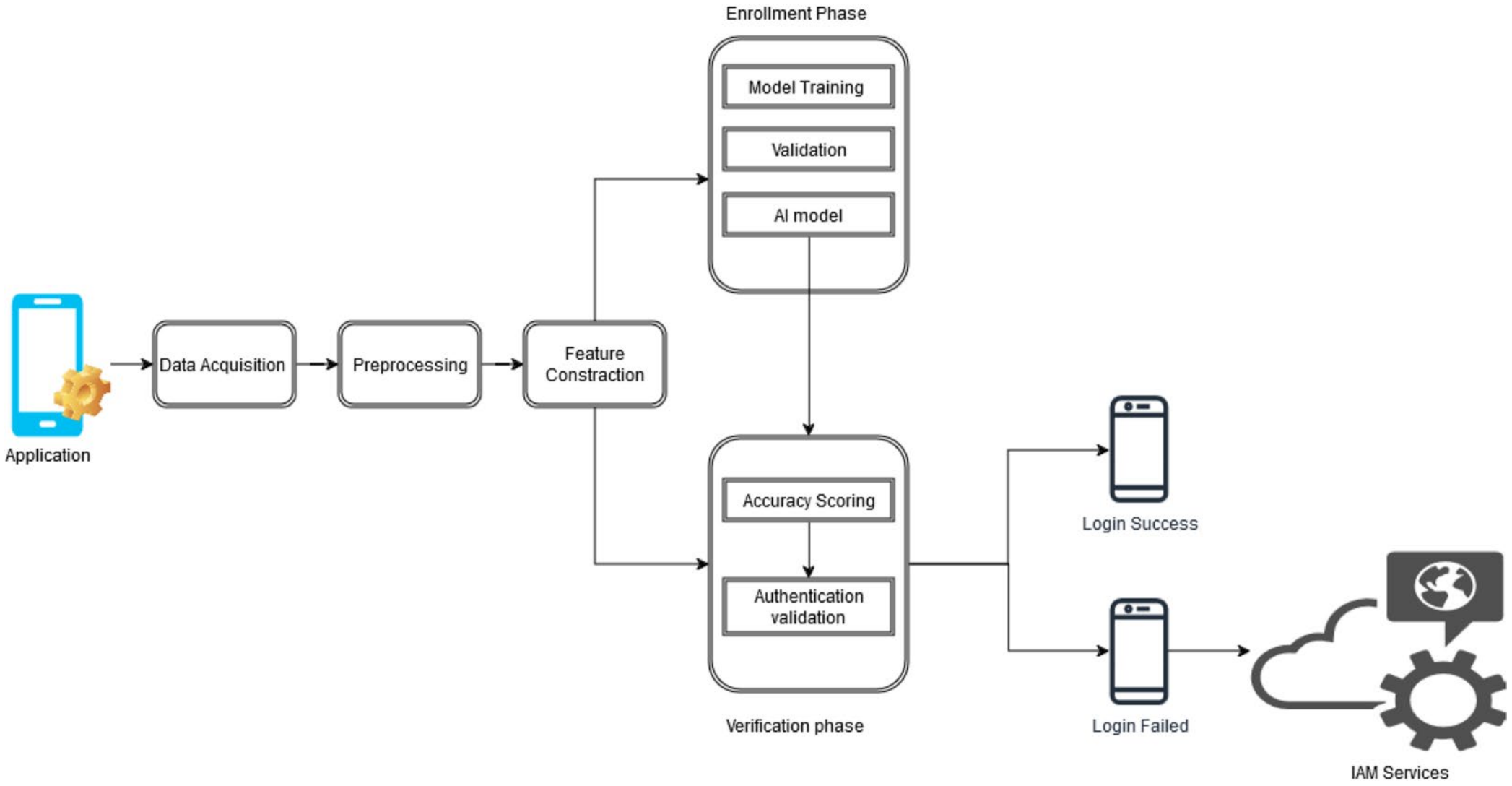

**Fig. 2** End-to-end BTFA framework. The mobile application captures interaction and sensor data, which are preprocessed and transformed into features. During enrollment, user-specific models are trained and validated. At verification, the model computes a score that determines login success or failure, which is then enforced by IAM services

code, *X*, *Y*, Size), and (ii) *inertial sensors* at the device’s native rate: 3-axis accelerometer $(a_x, a_y, a_z)$ and 3-axis gyroscope $(\omega_x, \omega_y, \omega_z)$. Demographic fields (email, name, date of birth, phone, country) are used only for IAM provisioning and are never input to the models. Experiments use 12 users with a *session-disjoint* split: registration $\rightarrow$ train, subsequent logins $\rightarrow$ validation. We build two independent classifiers: a *touch model* and a *sensors model*. Each modality has its own preprocessing, feature space, scaler, and calibrated decision threshold.

Events are time-sorted and segmented into strokes via action transitions `down`(0)$\rightarrow$`move`(2)$\rightarrow$`up`(1). We discard degenerate strokes ($< 3$ samples or path extent $< \varepsilon$). Timestamps are converted to *seconds* and inter-event gaps clipped to [1 ms, 1 s] for numerical stability. We fit a *StandardScaler* on the *training* fold only (after concatenating all training steps), remove near-zero-variance columns via a train-time mask, persist {scaler, mask}, and apply them unchanged to validation. Variable-length strokes are batch-packed and fed to a BiLSTM with attention pooling.

Accelerometer and gyroscope streams are processed *independently of touch*. Per session, samples are time-sorted and segmented into *fixed-duration windows* of length $\Delta T$ (contiguous; a small overlap used). For each window we compute per-axis summary statistics (mean, standard deviation, RMS) for $(a_x, a_y, a_z, \omega_x, \omega_y, \omega_z)$ and the axis-invariant magnitudes. Windows with large temporal gaps are dropped rather than imputed. As with touch, a *StandardScaler* and variance mask are fit on the *training* fold only and reused verbatim at validation. Window sequences are fed to a temporal model (BiLSTM with attention).

Touch sequences violating the timing clip or with negligible path extent are discarded. For sensors, short gaps are tolerated within windows; windows with gaps exceeding a preset tolerance are dropped rather than imputed. No synthetic samples are introduced. All data-dependent transforms (*scalers, variance masks, thresholds*) are fit exclusively on training data for each modality and reused as artifacts at validation time. Decision thresholds are selected per user and per modality using validation scores.

### 4.4 Enrollment phase

The enrollment phase is a critical step where the system establishes a unique behavioral profile for each user. During this phase, users interact with the application by performing predefined actions such as entering their credentials and demographic information on the registration screen. Behavioral data, including touch interactions and sensor readings from the accelerometer and gyroscope, are captured in real time. Concurrently, the system records sensor data in three dimensions (X, Y, and Z) to capture motion and orientation patterns. These data points are collected through the SensorEvent and MotionEvent APIs, ensuring precise and accurate measurements. The raw data is processed to extract meaningful features, such as gesture trajectories, velocities, pressure patterns, and temporal characteristics. These features, with the biometric data, are used to construct a comprehensive behavioral profile unique to each user. This profile is stored securely within the system and serves as a baseline for authentication during future login attempts.

### 4.5 Verification phase

The verification phase is executed whenever a user attempts to log into the application. In this phase, real-time behavioral and sensor data are collected during the login process. These data are analyzed and compared against the user’s established behavioral profile, which was created during the enrollment phase. The system evaluates the incoming data by extracting and analyzing key features. These features are then matched against the stored profile using the BTFA framework. Advanced AI models process the comparison, ensuring accurate pattern recognition while accounting for minor variations in user behavior. To determine the legitimacy of the login attempt, the framework employs a predefined threshold that measures the similarity between the incoming data and the stored profile. If the similarity score exceeds the threshold, the system identifies the user as legitimate and grants access. Otherwise, access is denied, and the system flags the attempt as potentially unauthorized.

This phase ensures a secure and user-friendly authentication process by leveraging real-time behavioral biometrics and motion sensor data. The integration of AI-driven analysis in the verification phase not only strengthens security but also minimizes the risk of false positives and false negatives, providing a robust layer of protection for user accounts.

## 5 BTFA experimental setup

This section outlines the experimental setup for validating the BTFA framework. We developed an Android application to collect data, and recruited 10 participants to perform registration and login tasks. Behavioral and sensor data were captured during these tasks to create personalized profiles and evaluate the system’s performance in user authentication. The collected data was analyzed for metrics such as accuracy, precision, recall, and usability.

### 5.1 IAM Android mobile app

For the purpose of our study, we developed an Android application that enables users to perform registration at the first stage. The application prompts users to provide the required information, including email address, password, name, surname, date of birth, phone number, and country as shown in Fig. 3. The application also includes mechanisms for securely handling user data and adhering to privacy regulations. It operates in two phases: registration and login. During registration, users perform a series of touch actions, such as entering their data, while the application captures touch gestures (e.g., taps and swipes) and sensor data from the smartphone’s accelerometer and gyroscope. During the login phase, users perform login actions, and the application records additional touch gestures and sensor data using Android APIs. All collected data is stored securely for offline analysis.

## 5.2 Participants

We recruited 12 participants for the study based on specific criteria, primarily IT engineers who work from home and use the IAM mobile application. Before participation, all individuals provide informed consent, acknowledging their understanding of the study’s objectives and the data collection process. They were assured that their personal information would remain confidential and that the data would be used solely for research purposes. The participant pool consisted of 2 students, 2 employees, and 8 IT engineers, representing a mix of genders, ages, and educational backgrounds. Demographic details are shown in Table 1. The table illustrates the distribution of the participants over different parameters and properties. Participants included 6 males and 4 females, aged 20 to 36 years. To facilitate a smooth user experience, participants underwent a brief on boarding session. This included instructions for downloading and installing the IAM mobile application, as well as demonstrations of its features. This training ensures that participants are comfortable with the application and can effectively contribute to the study.

**Table 1** Participants demographics, N = 12

| Parameter | Property | # of participants |
| --- | --- | --- |
| Gender | Males | 7 (58%) |
| | Females | 5 (42%) |
| Age | 19-24 | 2 |
| | 25-30 | 5 |
| | 31-40 | 5 |
| Education | Master or PhD | 2 |
| | University (Bachelor’s) | 10 |
| Job | Non IT Employ | 4 |
| | IT employee | 8 |
| Job location | Office | 5 |
| | Remotely | 7 |

Although number of participants is modest, cross-user impostor are combined with many sessions per user—produce thousands of trials, which principally determine the precision of ROC/AUC and FAR/FRR estimates in biometric evaluation.

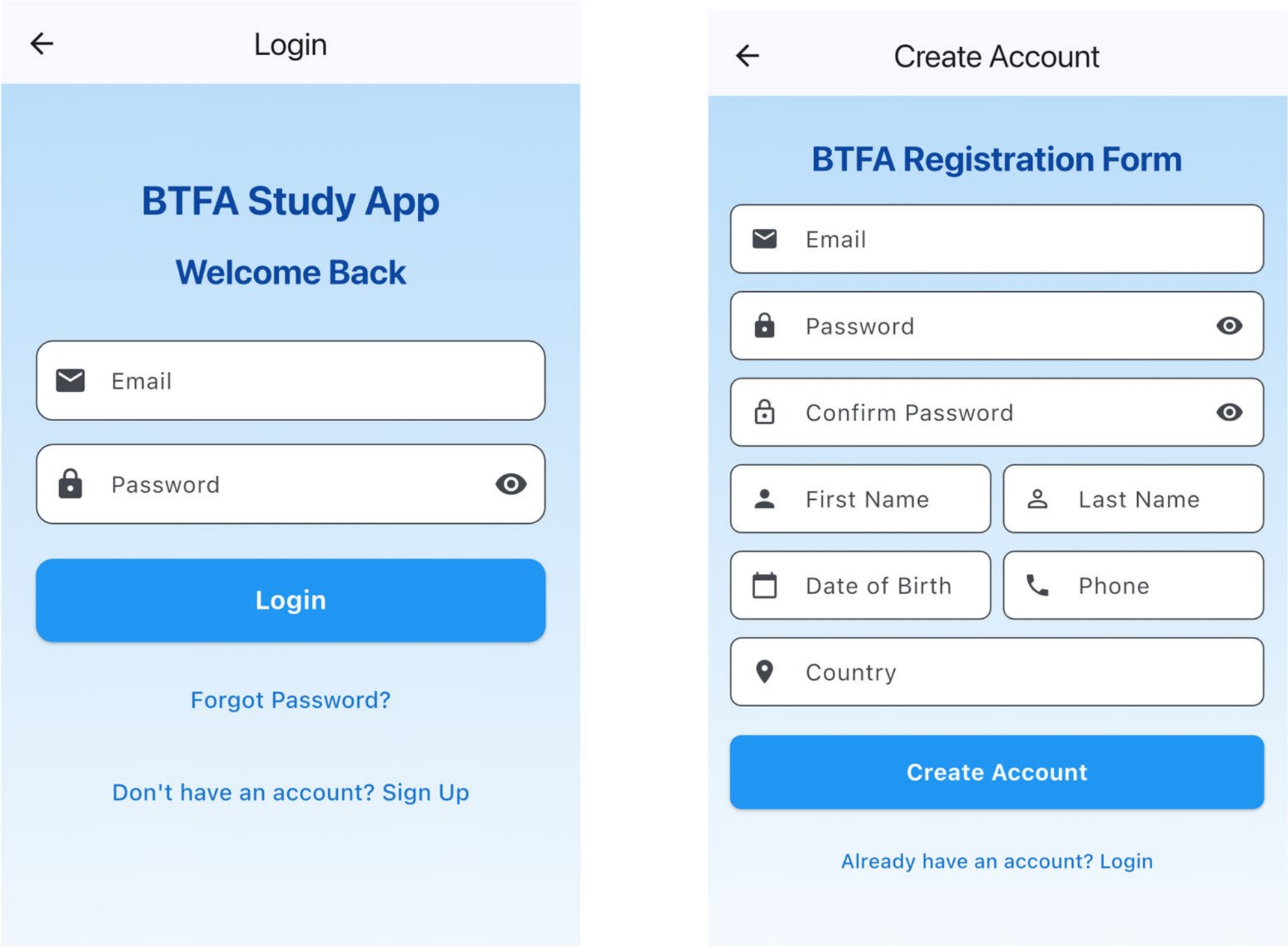

(a) Application Login Screen

(b) Application Registeration Screen

**Fig. 3** Application registration and login screen

## 5.3 Bootstrap analysis

We quantified how long BTFA takes to initialize and operate by measuring two durations: the end-to-end *registration* (i.e., enrollment) time and the end-to-end *login* (i.e., authentication) time. Summary statistics are reported in Table 2. Enrollment took 116 s on average (median 107 s, min–max 73–201 s), reflecting the multi-prompt capture required to build a stable behavioral profile. Login was substantially shorter at 32 s on average (median 29 s, min–max 17–48 s).

BTFA processes the behavioral stream continuously and issues an *early* decision once the posterior crosses the operating threshold; therefore, recognition typically completes before the full login span elapses (Table 2). In practice, this bounds an opportunistic attacker’s post-access action window to *tens of seconds*, with earlier cut-off at stricter operating points—highlighting the standard security–usability trade-off (tighter thresholds reduce FAR at the cost of modestly longer time-to-decision).

## 5.4 Bootstrap analysis

We quantified how long BTFA takes to initialize and operate by measuring two durations: the end-to-end *registration* (enrollment) time and the end-to-end *login* (authentication) time. Summary statistics are reported in Table 2. Registration took 116 s on average (median 107 s, min–max 73–201 s), reflecting the multi-prompt capture required to build a stable behavioral profile. Login was substantially shorter at 32 s on average (median 29 s, min–max 17–48 s).

BTFA processes the behavioral stream continuously and issues an *early* decision once the operating threshold is met; therefore, recognition often completes before the full login span elapses. Conservatively, the attacker’s post-access window is bounded by the observed login times in Table 2—median 29 s, mean 32 s, and worst-case 48 s. This highlights the security–usability trade-off: tighter thresholds lower FAR at the expense of a modest increase in time-to-decision.

## 5.5 BTFA model architecture

We train *two* independent sequence classifiers—one for *touch* and one for *sensors*. For each enrolled user $u$, we adopt a *one-vs-all* scheme: a binary model distinguishes $u$’s sequences (positives) from all other users’ sequences (negatives). Models are trained on registration data and validated on subsequent logins (session-disjoint split). Each example is a variable-length sequence $\{x_t\}_{t=1}^{T}$ of modality-specific features (touch: anchored position $a_x, a_y$, frame deltas $\Delta x, \Delta y$, speed $v$, turn-rate $\Delta\theta$; sensors: per-window statistics for accelerometer/gyroscope). Sequences are batch-packed with their true lengths (no temporal resampling).

A bidirectional LSTM processes the sequence and emits hidden states $H \in \mathbb{R}^{T \times D}$. A learned scalar attention scores each timestep; scores over valid (unpadded) steps are softmax-normalized and used to compute a weighted sum, producing a fixed-dimensional vector $z \in \mathbb{R}^{D}$. A dropout-regularized fully connected layer maps $z$ to two logits $\ell \in \mathbb{R}^2$, followed by `softmax`. The second logit corresponds to the *target-user* class, and we use $p = \text{softmax}(\ell)$ as the match score.

We optimize cross-entropy loss with Adam on balanced batches of positives/negatives (per user and per modality). No cross-modal fusion is used in this work; touch and sensors are trained and evaluated with separate models and scalers.

Generalization to unseen users. We use leave-one-subject-out (LOSO) validation to estimate performance on unseen users. We report aggregate metrics with confidence intervals and full operating curves (ROC; FAR–FRR) rather than single points.

**Table 2** Bootstrapping time statistics for registration and login in seconds

| | Mean | Median | Min | Max |
|---|---|---|---|---|
| Registration | 116 | 107 | 73 | 201 |
| Login | 32 | 29 | 17 | 48 |

## 5.6 Training and evaluation

For each enrolled user $u$ and for each modality (touch, sensors), we train an independent one-vs-all binary classifier using the encoder described in Section 5.5. Inputs are variable-length sequences; all preprocessing and scalers are fit on the training fold only and reused unchanged on validation to avoid leakage. Models are trained with cross-entropy loss and the Adam optimizer over multiple epochs. Training batches contain positives (user $u$) and negatives (all other users) drawn from the training split.

We adopt a session-disjoint split: *registration* data for training and *login* data for validation. In this work, we report results on the validation fold only (no separate held-out test set).

For each per-user model, we compute validation scores $p = \text{softmax}(\ell)$, and select a single operating threshold on the validation ROC. As defined in Section 6.2, we report per-user *Accuracy*, *Precision*, *Recall*, *F1*, *ROC-AUC*, and *EER*. We additionally present: (i) a *macro ROC* plot (TPR averaged over users on a common FPR grid) and the mean of per-user ROC-AUC values, and (ii) an *aggregate confusion matrix* obtained by summing per-user confusion matrices computed at each user’s threshold.

## 6 Experimental result

This section presents the experimental results for the proposed BTFA framework, based on data collected from the Android application during user interactions. The results are analyzed across several key metrics, including accuracy, precision, recall, and usability. We also assess the system’s performance in authenticating legitimate users and identifying unauthorized access attempts under realistic conditions. Additionally, participant feedback and error analysis are incorporated to provide a comprehensive evaluation of the framework’s effectiveness and robustness. The findings are discussed in the context of both system performance and user experience.

### 6.1 Dataset

The dataset employed in this study comprises 38,542 data points, including behavioral and sensor-based data captured during user registration and login interactions. Behavioral data includes touch gesture characteristics such as gesture type, touch coordinates, pressure, and duration. Sensor data consists of accelerometer and gyroscope readings along the three axes (X, Y, and Z), reflecting device movements. Each data entry is associated with a unique user identifier and timestamp. Before analysis, the dataset underwent preprocessing steps, including data cleaning, normalization, and feature extraction, ensuring quality and consistency for evaluating the proposed authentication model as described in Section 4.3.

### 6.2 Evaluation metrics

To comprehensively evaluate the performance of the proposed model, we employ a diverse set of evaluation metrics, each providing unique insights into different aspects of the model’s behavior:

- **Accuracy**: Measures the overall proportion of correct predictions made by the model.
- **Precision**: Evaluates the proportion of positive predictions that were correctly classified.
- **Recall (Sensitivity)**: Assesses the model’s ability to identify actual positive cases accurately.
- **F1-Score**: Provides a balanced metric combining precision and recall, particularly useful in cases of class imbalance.
- **AUC (Area Under the ROC Curve)**: Quantifies the model’s capability to distinguish between different classes across various classification thresholds.
- **EER (Equal Error Rate)**: Identifies the threshold at which the false acceptance rate equals the false rejection rate, highlighting an optimal balance between security and usability.

### 6.3 Touch model results

We evaluate a touch-only BTFA variant using the same preprocessing and fixed-length windows as in Section 4.3. Evaluation is subject-disjoint with per-user thresholds selected on validation and fixed on test. The performance metrics we evaluate for the Touch Model include key statistical measures that provide insights into the model’s effectiveness across various dimensions. The Touch Model demonstrates a relatively robust performance across various metrics.

Table 3 presents descriptive statistics summarizing the performance metrics of the touch-based authentication model. The table includes the mean, median, standard deviation (SD), minimum, and maximum values for accuracy, precision, recall, F1-score, Area Under the Curve (AUC), and Equal Error Rate (EER). The mean accuracy of the touch model is approximately 72.79%, with recall achieving the highest average value of 92.50% among the metrics. The EER has an average value of 28.48%, highlighting the trade-off between false acceptance and false rejection rates. The consistently high recall values suggest that genuine users were usually recognized correctly, while the moderate precision and accuracy reflect the challenge of discriminating impostors in the touch-only setting. The variability across users (std values) highlights inter-user behavioral differences.

We conducted Receiver Operating Characteristic (ROC) curve analysis to evaluate the performance of the touch model across ten individual users. Figure 4 shows the ROC curves for the touch-based model. The macro-average ROC yields an AUC of 0.79, while the micro-average ROC achieves a slightly higher AUC of 0.83, indicating reasonable overall separability of genuine and impostor attempts.

**Table 3** Descriptive statistics for BTFA touch model performance

| | Accuracy | Precision | Recall | F1 score | AUC | EER |
|---|---|---|---|---|---|---|
| Mean | 72.79 | 51.96 | 92.50 | 65.03 | 78.67 | 28.48 |
| Median | 74.44 | 48.91 | 100.00 | 61.90 | 77.80 | 29.35 |
| SD | 15.20 | 17.35 | 11.22 | 14.56 | 13.49 | 14.31 |
| Min | 48.00 | 31.58 | 68.75 | 48.00 | 57.21 | 4.69 |
| Max | 96.47 | 87.50 | 100.00 | 93.33 | 96.58 | 50.00 |

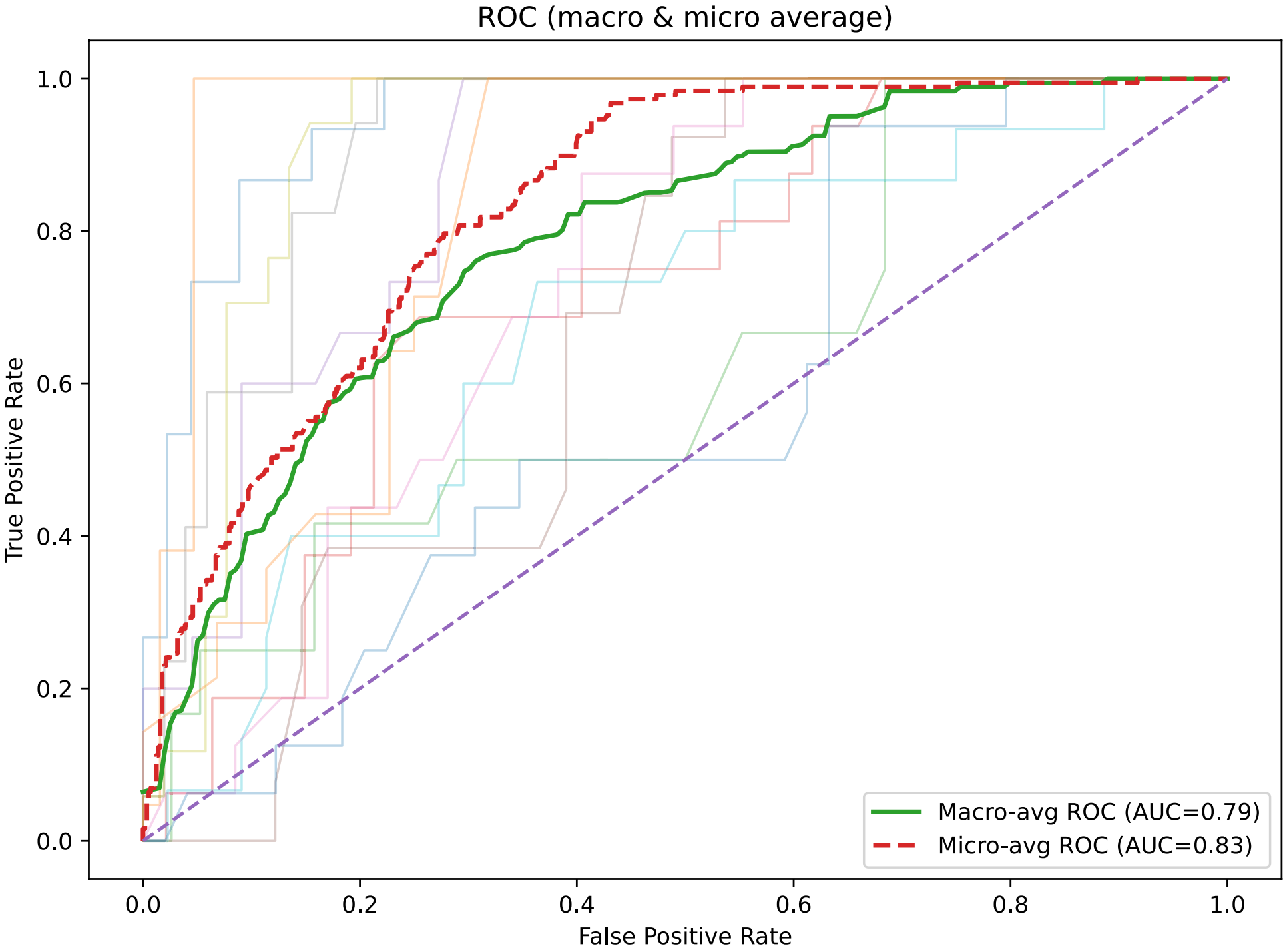

**Fig. 4** Receiver Operating Characteristic (ROC) curve for the touch-based BTFA model across 12 users

However, the curve shape confirms that touch-only features result in higher false acceptance at lower thresholds compared to sensor-based models, reinforcing the advantage of motion-sensor signals for robust BTFA performance.

The evaluation results indicate that the Touch Model demonstrates promising overall performance in biometric authentication, despite variability observed among individual users. These findings underscore the necessity for personalized model calibration and suggest opportunities for future optimization.

## 6.4 Sensor model results

We next evaluate the sensor-only BTFA variant, which leverages tri-axial accelerometer and gyroscope streams. Preprocessing, windowing, and subject-disjoint splits follow the same protocol as in Section 6.3.

Table 4 presents the descriptive statistics summarizing the performance metrics for the sensor-based authentication model. The results indicate high overall performance, with the sensor model achieving a mean accuracy of 93.15%, Precision 81.61%, Recall 97.85%, F1 88.43%, AUC 97.28%, and EER 6.84%. Notably, recall exhibits the highest average value, demonstrating the model’s strong capability to identify genuine user interactions. Additionally, the average EER highlights the model’s balanced trade-off between false acceptance and false rejection rates. The low standard deviation across all metrics reflects the consistent performance of the sensor model among different participants. These findings affirm the effectiveness and reliability of sensor-based authentication in distinguishing legitimate users from unauthorized attempts.

The ROC curve, shown in Fig. 5, for the sensor-based BTFA model demonstrates excellent discriminative capability, with a macro-averaged AUC of 97% and a micro-averaged AUC of 99%. Both curves lie close to the top-left corner, indicating that accelerometer and gyroscope dynamics provide a highly reliable signal for distinguishing genuine from impostor attempts. The narrow gap between macro and micro averages reflects consistent performance across users, with only minor variability in individual ROC curves.

Compared to the touch-based model, sensor-based authentication shows a much narrower spread in user-level metrics. The minimum AUC remains above 91%, and the median EER is only 6.17%, highlighting that even the least separable user still achieves secure operating points. At the equal-error operating point, the sensor model maintains high Recall (median 98.40%) with balanced Precision, indicating low rejection of genuine users while containing impostor acceptance. At stricter thresholds, FRR remains within single-digit percentages for most users, underscoring the practicality of the sensor-based approach for IAM deployment. The sensor model demonstrated consistently strong performance across all evaluation metrics. These results highlight the sensor model’s reliability and robustness in distinguishing legitimate users from impostors, making it a promising approach for behavioral biometric authentication.

**Table 4** Descriptive statistics for BTFA sensor model performance

| | Accuracy | Precision | Recall | F1 score | AUC | EER |
| --- | --- | --- | --- | --- | --- | --- |
| Mean | 93.15 | 81.61 | 97.85 | 88.43 | 97.28 | 6.84 |
| Median | 93.36 | 80.45 | 98.40 | 88.02 | 98.48 | 6.17 |
| SD | 5.40 | 13.91 | 1.74 | 8.58 | 2.96 | 5.31 |
| Min | 85.74 | 64.13 | 94.29 | 77.38 | 91.17 | 0.25 |
| Max | 99.78 | 99.38 | 100.00 | 99.57 | 99.99 | 14.60 |

## 7 Discussion

The experimental results demonstrated that the sensor-based BTFA model substantially outperforms the touch-based variant. From Tables 3 and 4, mean ROC–AUC improves from 78.67% to 97.28%, while mean EER drops from 28.48% to 6.84%. The ROC curves corroborate this gap: touch macro/micro AUCs are 0.79/0.83 as shown in Fig. 4, versus 0.97/0.99 for sensors as shown in Fig. 5. Precision and F1 likewise rise markedly under the sensor model while Recall remains very high.

The bar chart shown in Fig. 6 compares average performance for the touch-based vs. sensor-based BTFA models. The sensor model outperforms across all metrics—Accuracy 93.15% vs 72.79%, Precision 81.61% vs 51.96%, Recall 97.85% vs 92.50%, F1 88.43% vs 65.03%, and ROC–AUC 97.28% vs 78.67%. The largest gains are in Precision (+29.65 pts) and F1 (+23.40 pts), indicating fewer false accepts while maintaining very high recall—supporting a sensor-first BTFA configuration.

The sensor-based model showed higher robustness in scenarios with minimal touch interaction, suggesting that motion dynamics provide complementary behavioral cues. However, touch data provided finer-grained distinction of user-specific interaction patterns, particularly during keystroke and tapping activities.

Unlike traditional OTP-based 2FA, which is susceptible to phishing and SIM-swap attacks [33], the proposed BTFA model leverages intrinsic behavioral traits, making it more resilient against such threats. Compared to prior touch-only biometric studies [4, 18, 34, 35], integrating sensor data in this work led to a noticeable improvement in both accuracy and robustness.

The results of this study highlight how the proposed behavioral two-factor authentication (BTFA) approach can offer real value when applied in everyday mobile security systems. By using data from simple actions—like how a person touches their screen or how they naturally move their device—the system adds an extra layer of security without making the login process more complicated for users.

## 8 Study limitations

While this study provides promising evidence of BTFA’s effectiveness, it is important to note its scope. The evaluation was conducted with 12 participants using a purpose-built mobile application featuring registration and login screens.

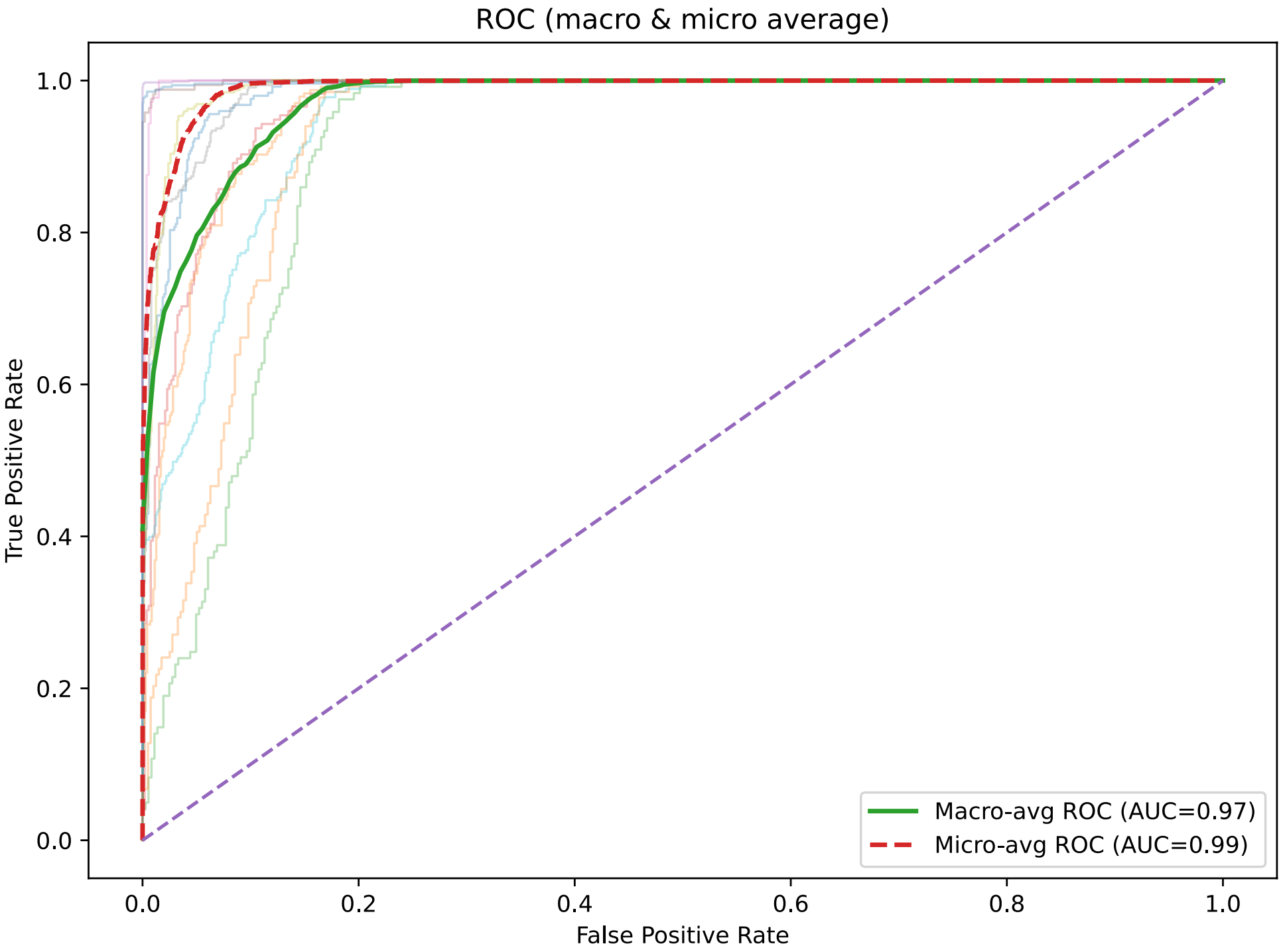

**Fig. 5** Receiver Operating Characteristic (ROC) curve for the sensor-based BTFA model across 12 users

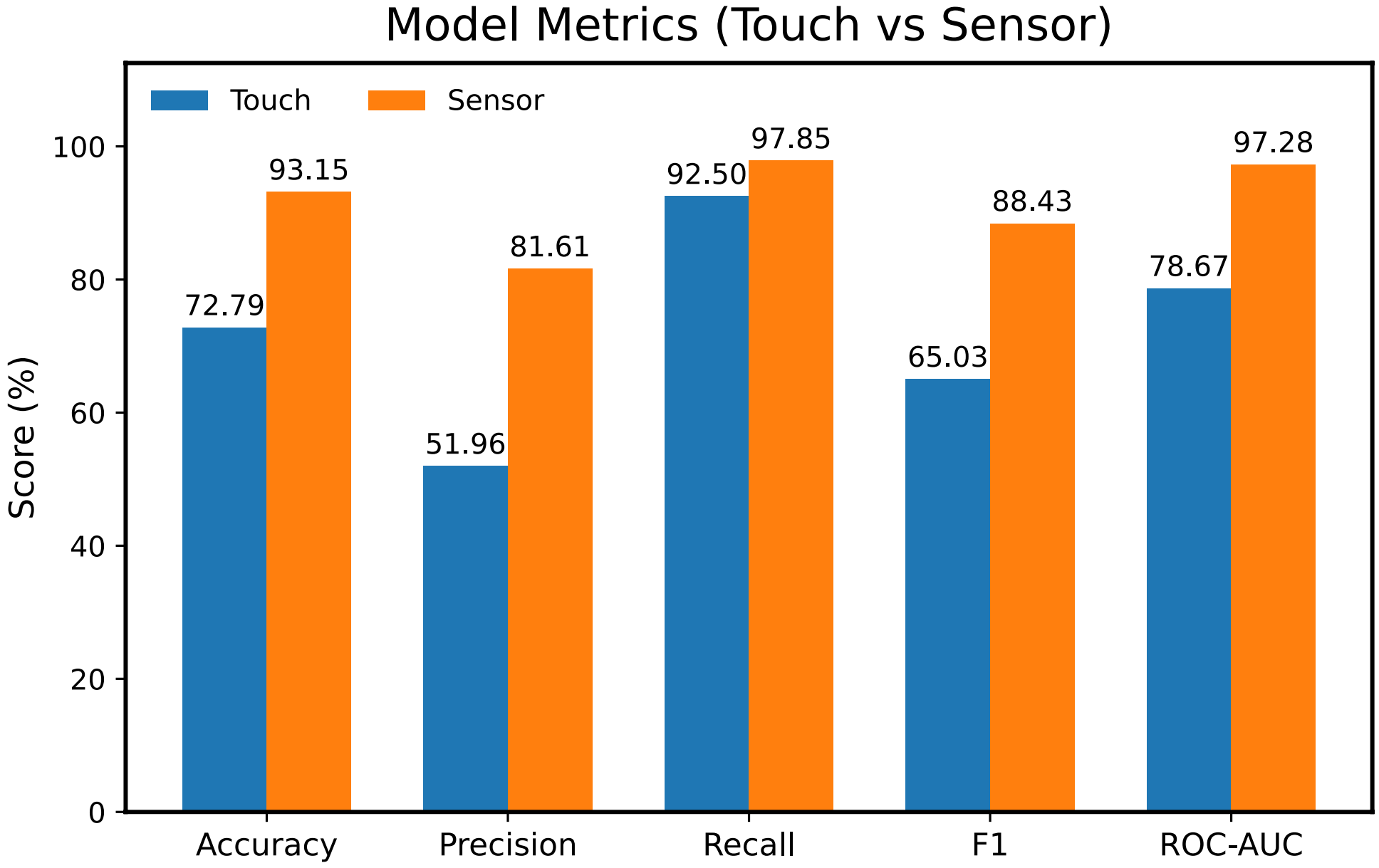

**Fig. 6** Average metrics for touch-based vs. sensor-based

This controlled setup was intentional to ensure clean data collection and reproducible evaluation. As a result, some aspects, such as long-term stability of behavioral patterns, larger-scale user diversity, and integration with complex IAM workflows, remain outside the present study. These will be explored in future work as we extend BTFA to broader and more dynamic deployment environments.

## 9 Conclusion

This study presented a behavioral two-factor authentication (BTFA) approach that makes use of how people naturally interact with their smartphones—through touch gestures and built-in sensors—to enhance login security. By focusing on data that users generate without even thinking about it, the system offers a way to strengthen authentication without adding extra steps or causing inconvenience. The results showed that combining touch data with sensor readings can effectively identify legitimate users, offering a smoother and more secure alternative to traditional methods like OTPs or authentication apps.

While the findings are encouraging, there’s still room for improvement and exploration. One area for future work is testing the system in more dynamic, real-world settings where user behavior might vary due to factors like movement, distractions, or different device types. Another interesting direction would be expanding this approach into continuous authentication, where the system doesn’t just verify identity at login but keeps ensuring the right person is using the device throughout the session. Additionally, looking into ways to optimize the AI models for efficiency and privacy, especially for on-device processing, could make this solution even more practical for widespread use.

## Appendix A: Confusion matrix - touch

This appendix presents the aggregated confusion matrix derived from touch and sensor interaction data across all users, providing an overall assessment of the model’s performance in behavioral authentication.

In the Table 5, the confusion Matrix for touch behavioral biometric authentication across all users. The matrix combines the values from individual user evaluations to provide an overall assessment of model performance. It illustrates the counts of true positive (TP), false positive (FP), true negative (TN), and false negative (FN) predictions.

In the Table 6, the confusion Matrix for Sensor behavioral biometric authentication across all users. The matrix combines the values from individual user evaluations to provide an overall assessment of model performance. It illustrates the counts of true positive (TP), false positive (FP), true negative (TN), and false negative (FN) predictions.

**Table 5** Aggregated confusion matrix across all users

| | Predicted | |
| --- | --- | --- |
| True | Negative | Positive |
| Negative | 385 | 181 |
| Positive | 14 | 173 |

**Table 6** Aggregated confusion matrix across all users

| | Predicted | |
| --- | --- | --- |
| True | Negative | Positive |
| Negative | 9781 | 641 |
| Positive | 63 | 3410 |

**Acknowledgements** The authors would like to thank participants for their participation in this experiment. A special thanks to our colleagues for their feedback on the earlier version of this paper.

**Author Contributions** Ahmed Mahfouz, Kamal ALMouh, and Khouloud Samrouth developed the methodology and study for this paper and authored the main manuscript. Nader Bakir contributed to the data curation, preparation of figures and tables, sections on related work, and visualizations. Gerard Chalhoub supervised the work and provided direction. All authors reviewed the manuscript.

**Data Availability** No datasets were generated or analysed during the current study.

## Declarations

**Competing interests** The authors declare no competing interests.